\documentclass[aapm,mph,amsmath,amssymb,reprint]{revtex4-2}

\usepackage{graphicx}
\usepackage{dcolumn}
\usepackage{bm}

\makeatletter
\appdef\@floatboxreset{\linespread{1}\selectfont}
\@ifclasswith{revtex4-2}{preprint}{\def\table@hook{\footnotesize}}{}
\makeatother

\begin{document}

\title[Fast neutrals not detected by a retarding field energy analyser]{Fast neutrals at the electrode of an argon radio-frequency discharge: what a retarding field energy analyser does not detect}

\author{Felipe Soberon}
 \email{felipe.soberon@gmail.com}
 \affiliation{Independent Researcher}

\date{31 December 2026}

\begin{abstract}
Retarding field energy analysers (RFEAs) measure the energy of the ions that impinge on an electrode, but they do not detect
neutrals. In an argon plasma, the Ar$^+$ ions transfer part of their energy to Ar atoms by charge exchange in the sheath, and the
fast Ar neutrals created also reach the electrode. Here we calculate how much of this bombardment an RFEA does not detect. A Monte Carlo
model follows the Ar$^+$ ions and the fast Ar neutrals across a collisional 13.56~MHz sheath with a maximum sheath voltage of 2000~V, at pressures
from 0.5 to 10~Pa. The total energy that reaches the electrode per ion changes little with the pressure, but the share brought by the
Ar neutrals increases from 14~\% at 0.5~Pa to 27~\% at 1.33~Pa and 70~\% at 10~Pa. A lower Ar$^+$ ion energy at a higher pressure
therefore does not mean that less energy per ion reaches the electrode. The share of the neutrals can be estimated from the
mean ion energy if the mean sheath voltage is known. The Ar$^+$ ions arrive close to the normal. The Ar neutrals are more than 80~\% of the
particles above 35~eV that arrive at more than 10$^\circ$ from it, which is of interest for the etching of high aspect ratio features.
The calculated angular widths are similar to published values. The model overestimates the mean ion energy measured in
one published experiment and underestimates that measured in another, so the shares given here are estimates.
\end{abstract}

\keywords{Plasma sheath, Radio-frequency sheath, Fast neutrals, Charge exchange collision, Angular distribution, Retarding field energy analyser (RFEA)}
\maketitle

\section{\label{Introduction}Introduction}

The energy of the particles that impinge on a surface is important in plasma etching and deposition. It is common to describe this bombardment with the ion energy distribution function (IEDF), which is determined by the transport of the ions across the plasma sheath~\cite{Kawamura1999}. Retarding field energy analysers (RFEAs) are commonly employed to measure it. Compact devices can be placed directly on a radio-frequency biased electrode~\cite{Gahan2008}, and the IEDF is derived from the current of ions that reach a collector as a function of the voltage of a discriminating grid.

An RFEA detects charged particles only. A neutral atom is not affected by the voltages of the grids and does not contribute with its charge to the current at the collector. This is not a limitation if all the energetic particles are ions. However, ions collide with the background gas in the sheath. In a charge exchange collision, the fast ion takes an electron from an atom of the background gas and continues as a neutral with almost the same velocity, and the atom becomes a slow ion. The energy that the ion had gained up to that point is not lost. It can be carried to the electrode by a neutral that the RFEA does not detect. In argon the ion and the atom are of the same species, and the cross section for this process is large~\cite{Phelps1994}. A considerable part of the energetic particles that act on the substrate could therefore be missing from the measured IEDF.

It is known that fast neutrals can contribute to the energy delivered to the substrate in a radio-frequency discharge. Liu et al.~\cite{Liu1990}, for instance, measured the energies and angles of the ions at the electrode, and noted that the neutrals can bring a significant part of this energy when charge exchange collisions are frequent. Manenschijn and Goedheer~\cite{Manenschijn1991} calculated the energies and angles of ions and neutrals in argon for a wide range of pressures and voltages, and gave simple expressions for the mean energies as a function of the ratio of the width of the sheath to the mean free path of the ions. They concluded that the neutrals contribute significantly to sputtering when this ratio is above one. May et al.~\cite{May1992} calculated a number of neutrals above 10~eV that increases from 0.09 to 1.9 per ion between 0.13 and 4~Pa (1 and 30~mTorr), and combined the ions and the neutrals in one energy distribution. Mizutani and Hayashi~\cite{Mizutani1999} fitted a sheath model to ion energies measured in a mixture of argon and oxygen, and calculated 1.3 neutrals per ion. Upadhyay et al.~\cite{Upadhyay2020} calculated the energies and angles of both in a capacitively coupled reactor, and compared those of the ions with published experimental data. They found a wider distribution of angles for the neutrals, and a flux of neutrals that increases with the pressure up to approximately that of the ions. Denpoh and Matsukuma~\cite{Denpoh2026} followed the neutrals in a sheath of argon and CF$_4$. In direct-current discharges, Mason and Allott~\cite{Mason1994} estimated with an analytical model a flux of fast neutrals at least twice that of the ions, with a similar mean energy. Ito and Cappelli~\cite{Ito2009} measured the energies of the neutrals at the cathode close to the normal, in agreement with a Monte Carlo simulation, and their simulations indicate that the neutrals can bring more energy than the ions. Measurements in radio-frequency discharges are scarce. Janes and B{\"o}rnig~\cite{Janes1993} measured the energy distribution of the argon neutrals at a powered electrode. Ichikawa et al.~\cite{Ichikawa2021} and Kawamura et al.~\cite{Kawamura2025} measured the angular distributions of ions and neutrals, and found a wider distribution for the neutrals. Schlichting and Kersten~\cite{Schlichting2023} replaced the collector of an RFEA by a thermal probe, and a large part of the energy flux to a grounded electrode remained when the ions were blocked. They assigned it mainly to fast neutrals.

These studies are mostly concerned with the neutrals themselves or with the process at the surface. The question from the point of view of the user of an RFEA has received less attention: if the bombardment of an electrode is characterized with an RFEA, how much of it is missed, and under which conditions can it be ignored? Here we calculate the part of the energy that is missing as a function of the pressure. An energy balance that is implicit in the expressions of Manenschijn and Goedheer is then used to estimate it from the mean ion energy and the mean sheath voltage, and it is tested with the simulations.

The angle of incidence is also important. In the manufacturing of 3D NAND memories, channel holes with a depth of more than 50 times their diameter are etched in dielectric layers~\cite{Huang2019}. In such high aspect ratio (HAR) features, a particle that arrives a few degrees from the normal hits the side wall before it reaches the bottom. The ions are directed by the electric field of the sheath. A neutral is not, and it keeps the direction that results from its last collision. The two are therefore expected to have different angular distributions.

Here we report a model of the transport of argon ions and fast neutrals across a radio-frequency sheath. The collisional sheath solution of Lieberman~\cite{Lieberman1989} is used to drive the ions, which are followed one by one with their elastic and charge exchange collisions. The neutrals created in these collisions are followed to the electrode, including their own elastic collisions with the background gas and the atoms that are set in motion by them. The energies and angles of incidence of the ions and of the neutrals are obtained separately and combined. This is done for a standard frequency of 13.56~MHz and for pressures from 0.5 to 10~Pa.

The combined distribution is used to describe the bombardment of the surface. This assumes that the effect of a particle depends on its mass and its kinetic energy, and not on its charge. The mass is the same for the ion and the neutral. The assumption is supported in part by the measurements of Mizutani and Nishimatsu~\cite{Mizutani1988} with neon, and it is discussed in section~\ref{Discussion}.

The paper is organized as follows. Section~\ref{Model} describes the model. Section~\ref{Results} presents the energies and the angles at one pressure, the effect of the pressure, and the energy balance. The results are compared with published experimental data in section~\ref{Measurements}. The meaning for users of RFEAs, the limits of the model and the extension to other gases are discussed in section~\ref{Discussion}, and the conclusions are given in section~\ref{Conclusion}.

\section{\label{Model}Model}

The model has two parts. The first one follows argon ions one by one from the sheath edge to the electrode, with a Monte Carlo treatment of the collisions with the background gas. The second part follows the neutrals created by these collisions. The model is one-dimensional in space, and the three components of the velocity are followed.

\begin{figure*}[tb]
\centering
\includegraphics[width=0.95\textwidth]{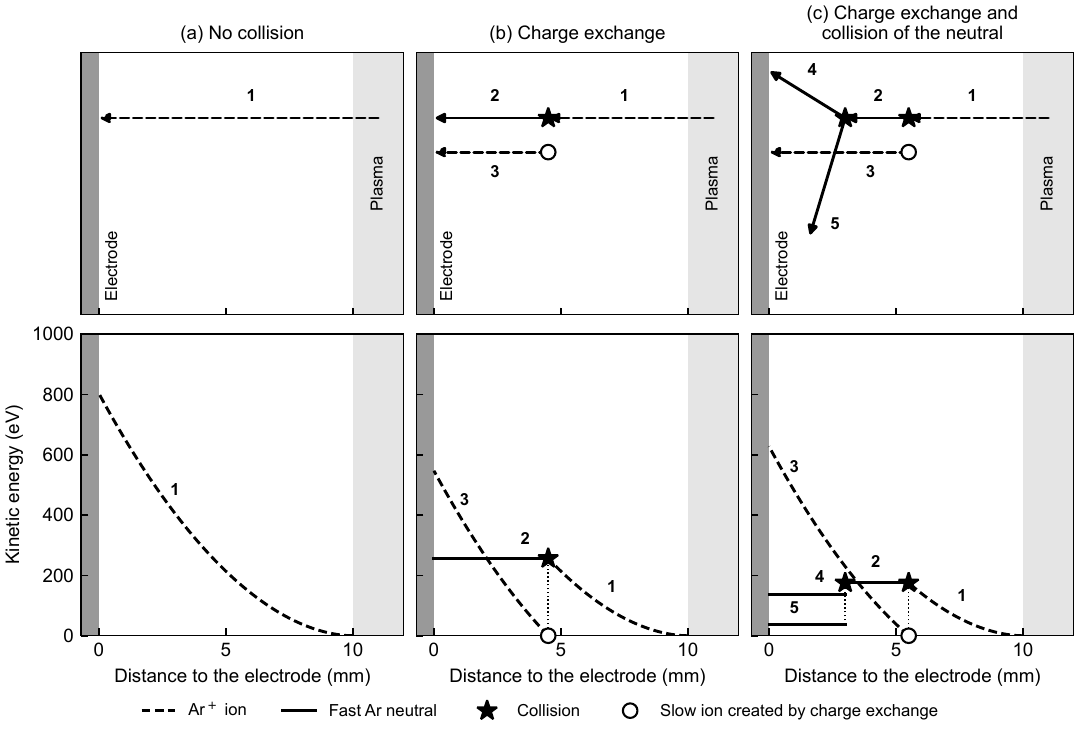}
\caption{Ions and fast neutrals in the sheath. Top: sketch of the paths. Bottom: kinetic energy as a function of the position, for the time-averaged potential of the sheath at 1.33~Pa with a maximum sheath voltage of 2000~V. (a) Ion without collisions (1). (b) Charge exchange: the ion (1) becomes a fast neutral (2), and a slow ion is created (3). (c) The fast neutral (2) collides with an atom of the background gas, and the energy is shared between two neutrals (4, 5). The angles are exaggerated. The horizontal axis is the distance to the electrode, $s_\text{m} - x$.}
\label{fig:Diagram}
\end{figure*}

Figure~\ref{fig:Diagram} illustrates the process. In the time-averaged potential of the figure, an ion without collisions gains the full energy of the sheath (a). In a charge exchange collision (b) the ion becomes a fast neutral, which keeps the energy gained up to that point but does not gain more. A slow ion is created at the same position, and it gains only the energy that corresponds to the rest of the sheath. The fast neutral can also collide with the background gas before it reaches the electrode (c). Its energy is then shared between two neutrals, which move in different directions. An RFEA detects only the ions that reach the electrode.

\subsection{Sheath}

The electric field is given by the analytical solution of Lieberman for a collisional, capacitive radio-frequency sheath~\cite{Lieberman1989}. The position $x$ is measured from the plasma side of the sheath, where $x=0$, to the electrode, where $x=s_\text{m}$. The position of the electron sheath edge at the phase $\phi$ is
\begin{equation}
\begin{gathered}
x(\phi) = s_0 H \int_0^{\phi} (\sin \zeta - \zeta \cos \zeta)^{1/2} \sin \zeta \, d \zeta, \\
H = \left( \frac{2 \lambda_\text{i} s_0}{\pi^2 \lambda_\text{D}^2} \right)^{1/2}, \quad s_0 = \frac{J}{e n_\text{s} \omega},
\end{gathered}
\end{equation}
where $J$ is the amplitude of the current density, $n_\text{s}$ the plasma density at the sheath edge, $\omega$ the angular frequency, $\lambda_\text{D}$ the Debye length and $\lambda_\text{i}$ the mean free path of the ions in this solution, and $e$ is the elementary charge. This mean free path is constant, $\lambda_\text{i} = 4.44 \times 10^{-3}/p$, in m, with the pressure $p$ in Pa. In the region without electrons the magnitude of the electric field is
\begin{equation}
|\mathcal{E}(x,t)| = \frac{J}{\epsilon_0 \omega} \left[ \cos(\omega t) - \cos \phi(x) \right],
\end{equation}
directed towards the electrode, where $\epsilon_0$ is the permittivity of free space, and it is zero otherwise. The current density $J$ is determined by the maximum sheath voltage, $V_0$. The sheath is not solved self-consistently with the plasma. The field is also not fully consistent with the ions that are followed: $\lambda_\text{i}$ corresponds to a cross section of $9.3 \times 10^{-19}$~m$^2$, and the cross sections used for the ions give $3.8 \times 10^{-19}$~m$^2$ at 100~eV, a mean free path 2.5 times longer.

\subsection{Ions}

The ions start at the edge of the fully expanded sheath with the Bohm velocity, directed towards the electrode, at a random phase of the radio-frequency cycle. They have no initial velocity parallel to the electrode. The trajectories are integrated with a time step of 100~ps, with the three components of the velocity. The background gas has a Maxwellian velocity distribution at 300~K.

\begin{figure}[htbp]
\centering
\includegraphics[width=\columnwidth]{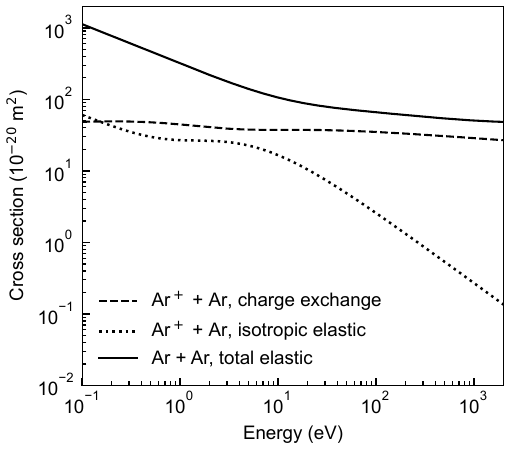}
\caption{Cross sections of the collisions of argon ions~\cite{Phelps1994} and fast argon atoms~\cite{Phelps2000} with the background gas, as a function of the energy in the laboratory frame. The total elastic cross section of the atoms includes the scattering at very small angles, which has little effect on their direction.}
\label{fig:CrossSections}
\end{figure}

Two types of collisions are included, with the cross sections given by Phelps~\cite{Phelps1994} (figure~\ref{fig:CrossSections}). Phelps divides the scattering into an isotropic part and a backward part, and the backward part is treated here as charge exchange. The exponent $m=2$ that he suggests for the isotropic part is used. This part, called isotropic elastic here, is isotropic in the centre-of-mass frame. In a charge exchange collision, the ion takes the velocity of the atom of the background gas, and a neutral is created with the velocity that the ion had before.

\subsection{\label{Neutrals}Neutrals}

A fast neutral is created in every collision of an ion. In charge exchange it is the ion itself after it is neutralized. In an elastic collision it is the atom of the background gas that receives part of the energy. At 1.33~Pa, for example, charge exchange creates 87~\% of the fast neutrals, and elastic collisions of the ions with the background gas create the other 13~\%. The neutrals created by elastic collisions have a lower energy, and receive only 2~\% of the energy given to the neutrals. The position and velocity of all the neutrals are recorded.

The neutrals move in straight lines between collisions. The distance to the next collision is drawn from an exponential distribution with the mean free path $1/(n_\text{g} \sigma)$, where $n_\text{g}$ is the density of the background gas. The total cross section $\sigma$ and the angle of scattering are calculated with the differential cross section of Phelps et al.~\cite{Phelps2000} for argon atoms in argon, which is strongly peaked in the forward direction at high energy. Their expressions were fitted for relative energies from 1~eV to 10~keV, and are extrapolated here to lower energies, which bring a small part of the energy. The argon atoms of the background gas are considered at rest when a collision of a neutral is calculated. After a collision both atoms are followed, because both can reach the electrode with a significant energy. A neutral is followed until it reaches the electrode, returns to the plasma, or has an energy below 0.1~eV.

The energy is conserved. For the case of section~\ref{sec:OnePressure}, 99.95~\% of the energy of the ions that arrive and of the neutrals created reaches the electrode, and the rest returns to the plasma or remains in the background gas of the sheath. At 10~Pa it is 98~\%.

\subsection{Simulation parameters}

The parameters are given in table~\ref{tab:Conditions}. Only the pressure is changed, so that its effect on the collisions can be observed alone. The width of the sheath changes with it, as a result of the sheath solution. In a real discharge, the density and the voltage would also change with the pressure. For each pressure 200\,000 ions are started, and more than 99~\% of them arrive at the electrode.

\begin{table}[htbp]
\caption{\label{tab:Conditions}Parameters of the simulations.}
\begin{ruledtabular}
\begin{tabular}{l@{\hspace{3pt}}l}
Gas & Argon, 300~K \\
Pressure & 0.5, 1, 1.33, 3, 5 and 10~Pa \\
Frequency & 13.56~MHz \\
Maximum sheath voltage, $V_0$ & 2000~V \\
Plasma density at the sheath edge, $n_\text{s}$ & $10^{16}$~m$^{-3}$ \\
Electron temperature & 3~eV \\
\end{tabular}
\end{ruledtabular}
\end{table}

Other voltages, densities and electron temperatures are used in section~\ref{Measurements}, to reproduce the conditions of published experiments.

\section{\label{Results}Results}

\subsection{\label{sec:OnePressure}Energies and angles at 1.33~Pa}

\begin{figure}[htbp]
\centering
\includegraphics[width=\columnwidth]{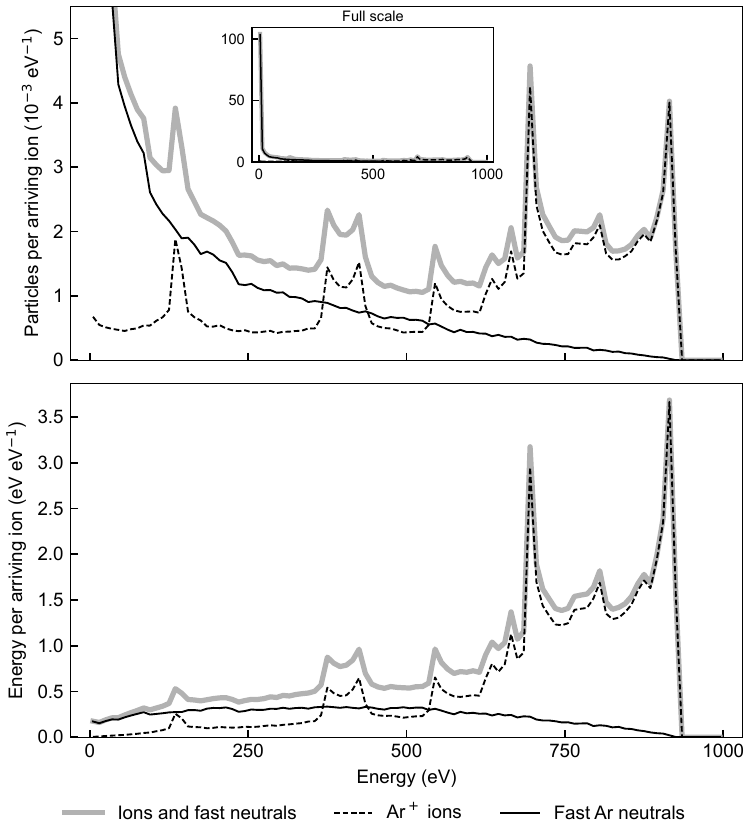}
\caption{Energy distributions of the ions, the fast neutrals, and both combined, at the electrode for argon at 1.33~Pa. Top: number of particles per arriving ion. The inset shows the full scale. Bottom: the same distributions multiplied by the energy, which gives the energy brought to the electrode.}
\label{fig:Energies}
\end{figure}

Figure~\ref{fig:Energies} shows the energy distributions of the ions and the neutrals at the electrode for a pressure of 1.33~Pa (10~mTorr). An RFEA would measure the distribution of the ions only. This has a group of ions at high energy, which crossed the sheath without charge exchange or had it far from the electrode, and a tail with peaks at lower energies caused by charge exchange and the modulation of the sheath~\cite{Wild1991}. The neutrals are most numerous at low energy, and their distribution extends to several hundred eV.

For every ion that arrives at the electrode there are 0.84 neutrals above 35~eV, taken here as a nominal threshold for sputtering. The ions bring on average 592~eV, and the neutrals 223~eV per arriving ion. The neutrals therefore bring 27~\% of the energy. This is the part that is missing if the bombardment is estimated from the ions alone.

\begin{figure}[htbp]
\centering
\includegraphics[width=\columnwidth]{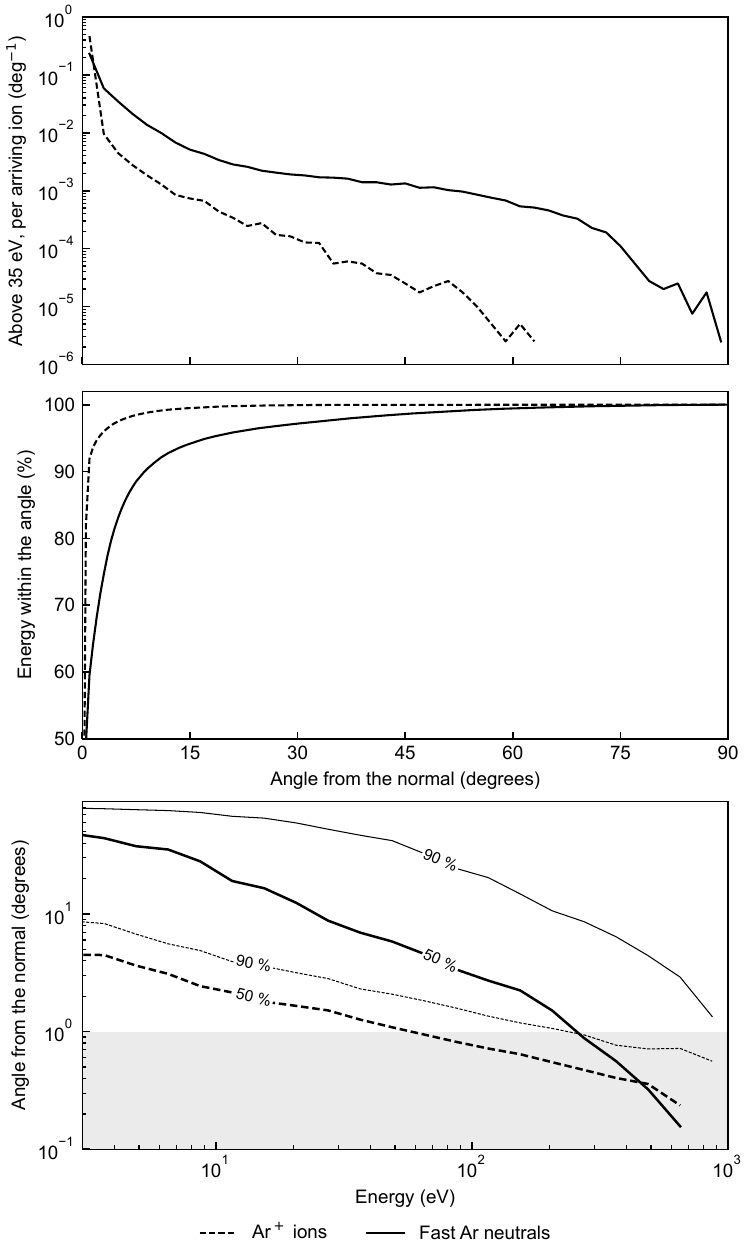}
\caption{Distribution of the angle of incidence, measured from the normal to the electrode, of the ions and the fast neutrals for argon at 1.33~Pa. Top: number of particles above 35~eV per arriving ion. Middle: percentage of the energy of each species, for all energies, that arrives within the angle. Bottom: angle of incidence as a function of the energy. 50~\% (the median) and 90~\% of the particles arrive within the angle of the thick and the thin lines, respectively. The angles below approximately 1$^\circ$ (shaded) are underestimated, because the ions start without velocity parallel to the electrode.}
\label{fig:Angles}
\end{figure}

The angles of incidence are shown in figure~\ref{fig:Angles}. They are measured from the normal to the electrode. The ions arrive close to the normal: 92~\% of their energy is within 1$^\circ$ and 98~\% within 5$^\circ$. After a charge exchange collision the new ion starts with the thermal velocity of the background gas and is accelerated by the field, so it is again directed to the electrode. The neutrals have a wider distribution, with 60~\% of their energy within 1$^\circ$ and 83~\% within 5$^\circ$. The angle depends on the energy, as shown in the bottom panel of figure~\ref{fig:Angles}. For both species it decreases as the energy increases, but the change is much larger for the neutrals. Their median angle is 12$^\circ$ between 10 and 35~eV, and 0.3$^\circ$ between 300 and 1000~eV, where it is similar to that of the ions. The median angle of the ions is 1.7$^\circ$ and 0.2$^\circ$ in the same ranges. Most of the neutrals of high energy are therefore almost as directed as the ions, although the values below 1$^\circ$ are underestimated. However, a part of them arrives at larger angles: between 300 and 1000~eV, 90~\% of the ions are within 0.7$^\circ$ and 90~\% of the neutrals within 4.7$^\circ$. The neutrals that arrive far from the normal have mostly a low energy.

\subsection{\label{sec:Pressure}Effect of the pressure}

\begin{figure*}[tb]
\centering
\includegraphics[width=0.85\textwidth]{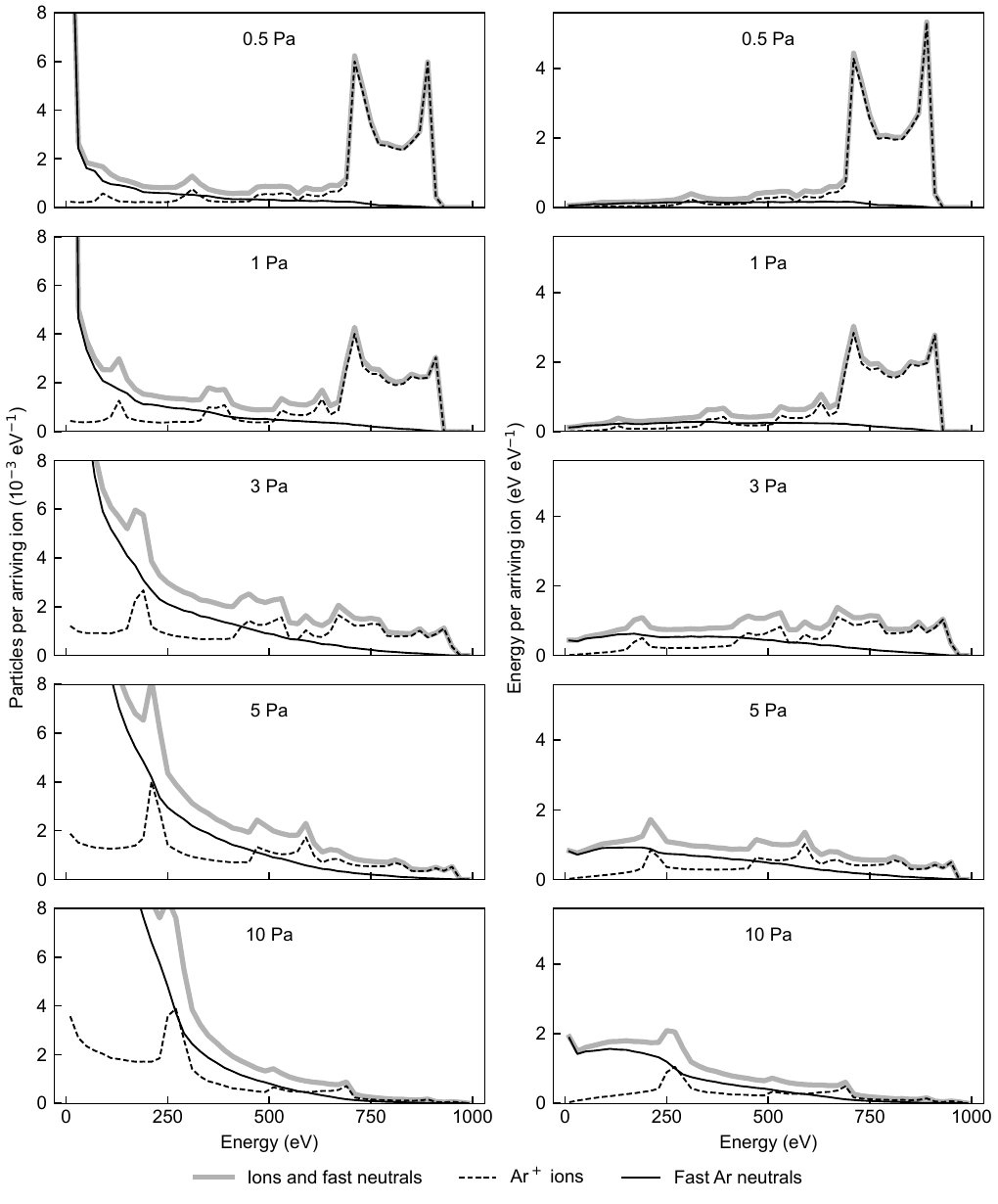}
\caption{Energy distributions of the ions, the fast neutrals, and both combined, at the electrode for argon at five pressures. Left: number of particles per arriving ion. The neutrals of the lowest energies are outside the scale. Right: the same distributions multiplied by the energy.}
\label{fig:PressureEnergies}
\end{figure*}

The energy distributions from 0.5 to 10~Pa are shown in figure~\ref{fig:PressureEnergies}, and the values are given in table~\ref{tab:Pressure}. As the pressure increases, the group of ions at high energy is reduced and the ions and neutrals of low energy increase. The width of the sheath decreases from 12.1 to 6.7~mm, but the mean free path decreases more, so the ions have more collisions. For an ion of 100~eV, the sheath is 0.55 mean free paths wide at 0.5~Pa and 6.0 at 10~Pa. The mean free path of the sheath solution is shorter, as explained in section~\ref{Model}.

\begin{table*}[tb]
\caption{\label{tab:Pressure}Ions and fast neutrals at the electrode as a function of the pressure. The values per ion are per ion that arrives at the electrode.}
\begin{ruledtabular}
\begin{tabular}{lcccccc}
Pressure (Pa) & 0.5 & 1 & 1.33 & 3 & 5 & 10 \\
\hline
Width of the sheath (mm) & 12.1 & 10.6 & 10.0 & 8.5 & 7.7 & 6.7 \\
Mean free path in the sheath solution (mm) & 8.9 & 4.4 & 3.3 & 1.5 & 0.9 & 0.4 \\
Mean free path of an ion of 100~eV (mm) & 22.1 & 11.0 & 8.3 & 3.7 & 2.2 & 1.1 \\
Width / mean free path of an ion of 100~eV & 0.55 & 0.96 & 1.2 & 2.3 & 3.5 & 6.0 \\
Mean energy of the ions (eV) & 690 & 623 & 592 & 462 & 372 & 257 \\
Energy of the neutrals per ion (eV) & 114 & 186 & 223 & 358 & 457 & 593 \\
Share of the energy, neutrals (\%) & 14 & 23 & 27 & 44 & 55 & 70 \\
Neutrals above 35~eV per ion & 0.39 & 0.68 & 0.84 & 1.6 & 2.3 & 3.5 \\
Energy of the ions within 1$^\circ$ (\%) & 95 & 93 & 92 & 89 & 87 & 84 \\
Energy of the neutrals within 1$^\circ$ (\%) & 77 & 65 & 60 & 42 & 32 & 20 \\
Energy of the ions within 5$^\circ$ (\%) & 99 & 98 & 98 & 96 & 95 & 94 \\
Energy of the neutrals within 5$^\circ$ (\%) & 91 & 86 & 83 & 72 & 62 & 47 \\
Ions beyond 10$^\circ$, above 35~eV, per 1000 ions & 6 & 10 & 12 & 18 & 24 & 31 \\
Neutrals beyond 10$^\circ$, above 35~eV, per 1000 ions & 33 & 85 & 126 & 376 & 718 & 1546 \\
\end{tabular}
\end{ruledtabular}
\end{table*}

\begin{figure*}[tb]
\centering
\includegraphics[width=0.85\textwidth]{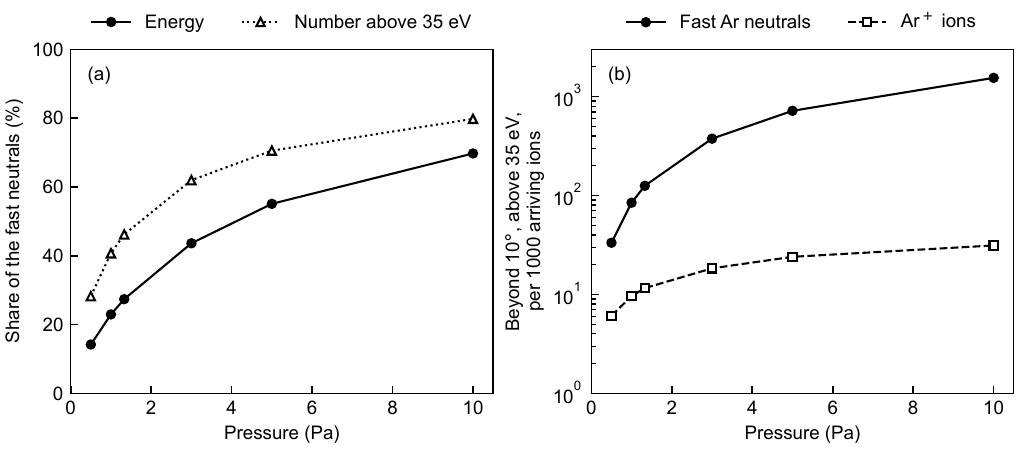}
\caption{Effect of the pressure. (a) Share of the fast neutrals in the energy that reaches the electrode and in the number of particles above 35~eV. (b) Ions and neutrals that arrive at more than 10$^\circ$ from the normal with more than 35~eV, per 1000 arriving ions.}
\label{fig:Summary}
\end{figure*}

The total energy per arriving ion is between approximately 800 and 850~eV at all pressures. The collisions remove little energy from the bombardment. They transfer it from the ions to the neutrals. The mean energy of the ions decreases from 690 to 257~eV, while the energy brought by the neutrals increases from 114 to 593~eV per ion. The share of the neutrals increases from 14 to 70~\%, and they bring half of the energy at a pressure between 3 and 5~Pa (figure~\ref{fig:Summary}(a)). An RFEA at 10~Pa would show a large reduction of the ion energy, although the energy that reaches the electrode per ion is almost the same.

\begin{figure*}[tb]
\centering
\includegraphics[width=0.85\textwidth]{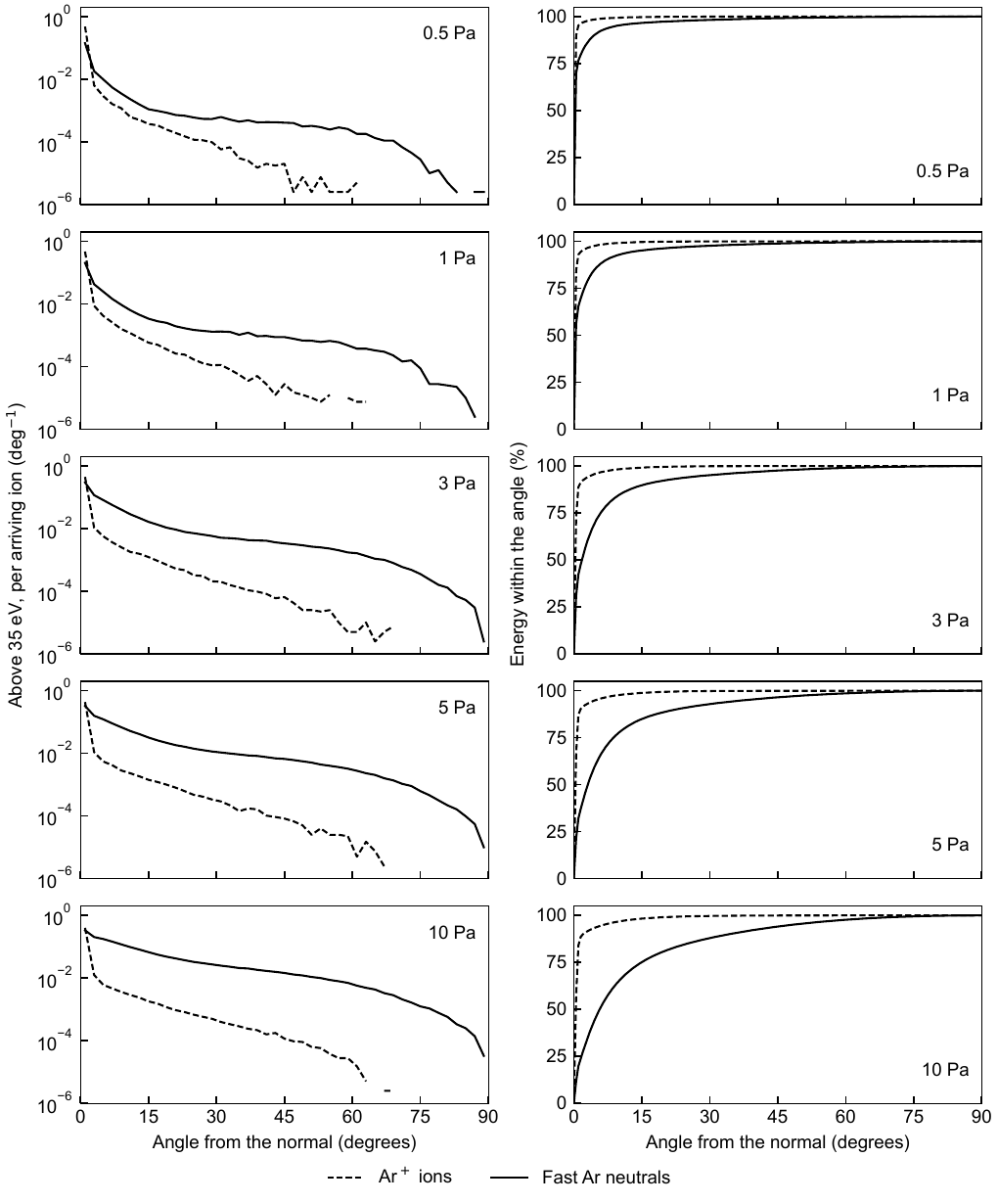}
\caption{Angles of incidence of the ions and the fast neutrals for argon at five pressures. Left: distribution of the angle for energies above 35~eV. Right: percentage of the energy of each species that arrives within the angle.}
\label{fig:PressureAngles}
\end{figure*}

The angles are shown in figure~\ref{fig:PressureAngles}. The ions remain directed at all pressures, with 94~\% of their energy within 5$^\circ$ at 10~Pa. The neutrals become less directed, because they have more collisions with the background gas before they reach the electrode, and at 10~Pa only 47~\% of their energy is within 5$^\circ$. The number of neutrals above 35~eV that arrive at more than 10$^\circ$ increases by a factor of approximately 46 between 0.5 and 10~Pa, and that of the ions by a factor of 5. The neutrals are 85~\% of these particles at 0.5~Pa and 98~\% at 10~Pa. Almost all the energetic particles that arrive far from the normal are therefore neutrals.

\subsection{\label{sec:Balance}Energy balance}

The energy per arriving ion found above is close to the mean sheath voltage $\overline{V}_\text{s}$, which is 803~V for this solution (0.4014 of the maximum sheath voltage). This is expected. When an ion is replaced by another in a charge exchange collision, the new ion continues from the same position, so each ion that arrives represents one charge that has crossed the complete sheath. If the current of ions at each position is not correlated in time with the field, the energy given by the field per ion that arrives is $e \overline{V}_\text{s}$, and it is divided between the ion and the neutrals. In a radio-frequency sheath this is an approximation, which is tested below. This balance is implicit in the expressions of Manenschijn and Goedheer~\cite{Manenschijn1991}, in which the ions and the neutrals together bring approximately $e \overline{V}_\text{s}$ per ion. Lieberman~\cite{Lieberman1989} also used the product of the ion current and $\overline{V}_\text{s}$ for the power of the ions. If the energy returned to the background gas and the plasma is neglected, the share of the neutrals is
\begin{equation}\label{eq:Balance}
F_\text{n} \simeq 1 - \frac{\langle E_\text{i} \rangle}{e \overline{V}_\text{s}},
\end{equation}
where $\langle E_\text{i} \rangle$ is the mean energy of the ions at the electrode. Two quantities have to be obtained in an experiment. The first one requires an IEDF that is complete down to low energy. The second one is not given by the IEDF. It is the difference between the time-averaged plasma potential and the self-bias voltage of the surface. The self-bias voltage alone may not be accurate enough~\cite{Manenschijn1991b}, and on an insulating substrate it is not the voltage of the electrode. An error of 10~\% in the ratio of the two quantities changes the share by up to 10 percentage points, so the estimate is less useful at low pressure, where the share is small.

\begin{figure*}[tb]
\centering
\includegraphics[width=0.95\textwidth]{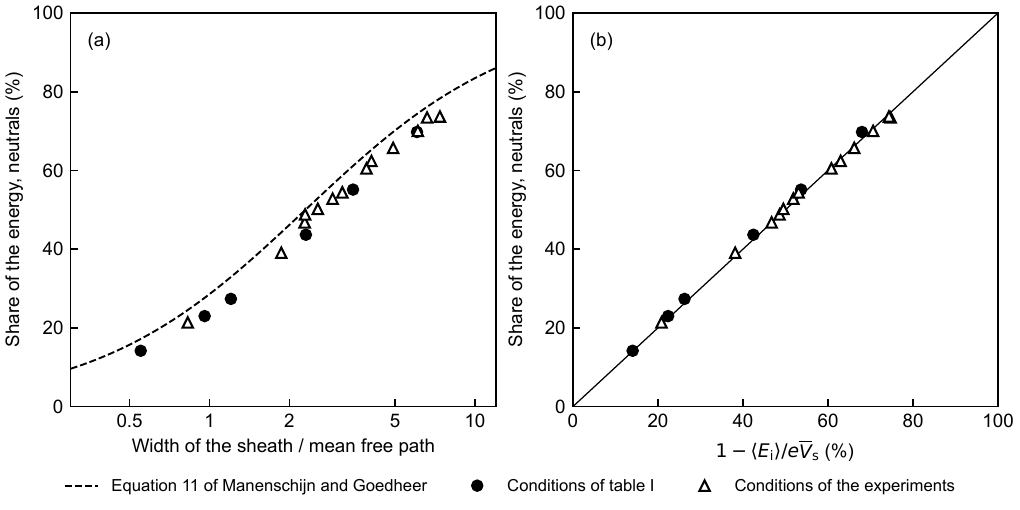}
\caption{Share of the energy brought by the neutrals to the electrode in the simulations, (a) as a function of the width of the sheath divided by the mean free path of an ion of 100~eV, and (b) as a function of the estimate of equation~\ref{eq:Balance}. The dashed line in (a) is calculated with equation~\ref{eq:Balance} from the mean ion energy given by equation 11 of Manenschijn and Goedheer~\cite{Manenschijn1991}. The solid line in (b) indicates equality.}
\label{fig:Balance}
\end{figure*}

Figure~\ref{fig:Balance}(a) shows the share for the conditions of table~\ref{tab:Conditions} and for those of the experiments of section~\ref{Measurements}, with mean sheath voltages from 100 to 917~V, as a function of the ratio of the width of the sheath to the mean free path of an ion of 100~eV. All the cases are close to one curve, although the voltages, the densities and the pressures are different. The share is one half when the sheath is between 2 and 3 mean free paths wide. The pressure alone does not determine it: at 4~Pa it is between 61 and 74~\% for the different voltages of one of the experiments. The curve obtained with equation~\ref{eq:Balance} from the expression of Manenschijn and Goedheer for the mean ion energy, $\langle E_\text{i} \rangle = e \overline{V}_\text{s}/[1 + 0.4\, r^{1.1}]$, where $r$ is this ratio, is up to 7 percentage points higher. They used another model of the sheath and other cross sections.

Figure~\ref{fig:Balance}(b) compares equation~\ref{eq:Balance} with the simulations. The difference in the share is less than 2 percentage points in all cases, and the total energy is between 0.95 and 1.06 times $e \overline{V}_\text{s}$. This agreement is in part the result of two effects of opposite sign. The field gives the ions more energy than the mean sheath voltage, probably because the slow ions created by charge exchange move faster when the field is high: at 10~Pa, under the conditions of table~\ref{tab:Conditions}, the energy of the ions and of the neutrals created is 1.08 times $e \overline{V}_\text{s}$. On the other hand, 2~\% of this energy is lost to the background gas and the plasma, and up to 8~\% in the other cases. The estimate has not been tested for sheaths wider than 7.4 mean free paths, where both effects can be larger. The test is a check of the balance within the model. It does not include the errors of an experiment.

\section{\label{Measurements}Comparison with experimental data}

The model is compared here with published experimental data from 13.56~MHz argon discharges, at the electrode with the high sheath voltage. The simulations use the conditions of each experiment. The maximum voltage of the sheath solution is chosen to give the mean sheath voltage of the experiment. This is the self-bias voltage, with the plasma potential added only for the first experiment, or an estimate. In each case 60\,000 ions are started, and the neutrals are followed down to 1~eV. The angular acceptance and the transmission of the instruments are not included, except where indicated. The density at the sheath edge is chosen as indicated for each experiment, and the electron temperature is 3~eV if it was not measured. The measured values were read from the published figures.

\subsection{Angles of ions and neutrals}

Ichikawa et al.~\cite{Ichikawa2021} measured the angular distributions of ions and neutrals separately at 4~Pa, for self-bias voltages from 300 to 900~V. They fitted a Gaussian function, $\exp(-\theta^2/\theta_\text{w}^2)$, to the central peak of each angular distribution. The parameter $\theta_\text{w}$ is called here the angular width. A larger angular width means that the particles arrive with a wider spread of angles. The simulations use a density at the sheath edge of $1.1 \times 10^{15}$~m$^{-3}$, 0.6 of the average density measured in the plasma, and the measured electron temperature of 3.5~eV. The measured plasma potential of 17~V is added to the self-bias voltage. In this comparison, and in the estimate for HAR features of section~\ref{Discussion}, a thermal velocity parallel to the electrode that corresponds to 300~K is given to the ions that arrive without having been scattered, and to the neutrals that they create. It is added after the transport of the ions, so it does not change their collisions. The detector is more sensitive to particles of high energy, but its sensitivity is not known, and the particles are weighted here with the square of their energy.

\begin{figure}[htbp]
\centering
\includegraphics[width=\columnwidth]{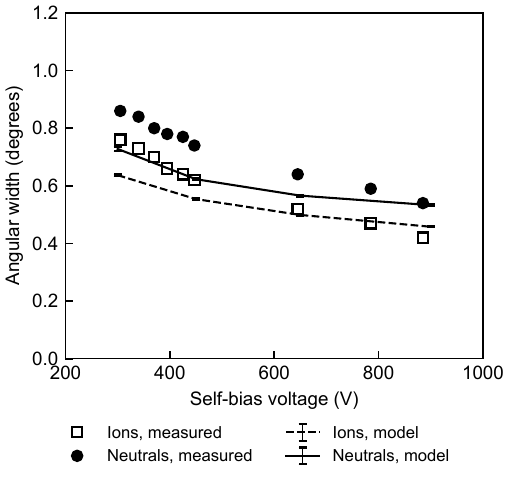}
\caption{Angular width of the ions and the neutrals at the powered electrode in argon at 4~Pa, as a function of the self-bias voltage. Symbols: experimental data of Ichikawa et al.~\cite{Ichikawa2021}. Lines: this model. The bars show only the statistical deviation of the fit.}
\label{fig:MeasuredAngles}
\end{figure}

The result is shown in figure~\ref{fig:MeasuredAngles}. The angular width decreases with the voltage for both species, and it is larger for the neutrals, as in the experimental data. However, the decrease is weaker in the model. The calculated angular widths are up to 16~\% lower than the measured ones at 300~V, and up to 10~\% higher at 900~V.

The absolute values depend on the weight and on the temperature. Without a weight the angular width of the ions is 0.79$^\circ$ at 300~V and 0.61$^\circ$ at 900~V, and with the third power of the energy it is 0.61$^\circ$ and 0.43$^\circ$. None of these weights gives the measured decrease, from 0.76$^\circ$ to 0.42$^\circ$. The authors obtained an ion temperature of 0.054~eV from their angular widths, twice the value used here, and the angular width of the ions without collisions is proportional to the square root of the temperature. With twice the density the angular widths change by approximately 6~\%. The agreement of the absolute values is therefore not a strong test of the model.

The ratio of the angular width of the neutrals to that of the ions is less sensitive to these choices. It is approximately 1.15 in the model for all the weights, and between 1.13 and 1.29 in the experimental data, where it increases with the voltage. This comparison is a test of the central peak, and not of the neutrals that arrive at large angles. A larger ratio, 1.5, was measured by Kawamura et al.~\cite{Kawamura2025} in a dual-frequency discharge.

\subsection{Energy of the ions}

\begin{figure*}[tb]
\centering
\includegraphics[width=0.85\textwidth]{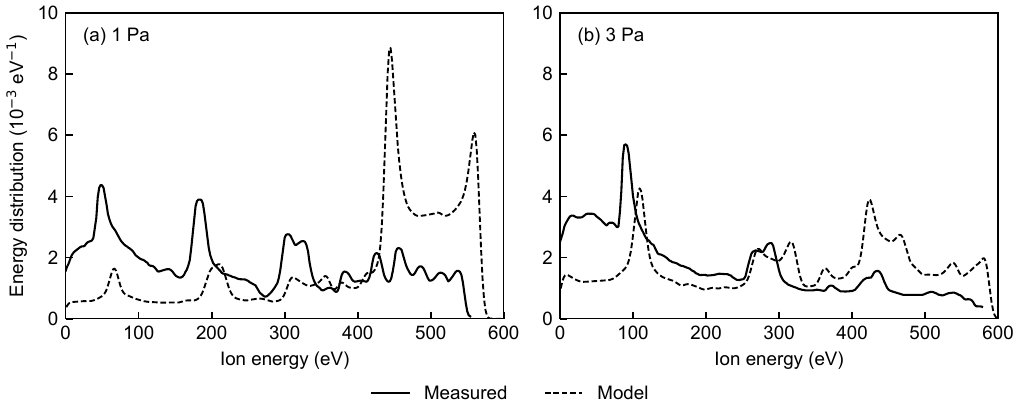}
\caption{Energy distributions of the ions at the small electrode in argon with a bias voltage of 500~V, at (a) 1~Pa and (b) 3~Pa. Solid: experimental data of Wild and Koidl~\cite{Wild1991}. Dashed: this model. All are normalized to the same area.}
\label{fig:MeasuredIons}
\end{figure*}

Wild and Koidl~\cite{Wild1991} measured the IEDF at different pressures for a bias voltage of 500~V, which is taken here as the mean sheath voltage. They used a retarding field analyser in a differentially pumped chamber. In their reactor the small electrode, where the ions are measured, is grounded, and the large one is powered. They explain that the distribution is the same as at a powered small electrode. Their scaling parameter gives the width of the sheath, 9.1~mm at 1~Pa and 6.8~mm at 3~Pa, and the density in the simulation is chosen to have the same width. Figure~\ref{fig:MeasuredIons} shows that the model gives the same type of structure, a series of peaks from the ions created by charge exchange, and the same trend, a transfer of ions from high to low energy as the pressure increases. The first peaks of the model are approximately 20~eV higher, at 67~eV instead of 48~eV at 1~Pa and at 109~eV instead of 90~eV at 3~Pa. The main difference is that a large part of the ions of the model has an energy close to the maximum, and this group is much smaller in the experimental data, where more ions have a low energy. The mean ion energy is 0.48 of $e \overline{V}_\text{s}$ at 1~Pa and 0.41 at 3~Pa in the experimental data, and 0.79 and 0.62 in the model.

In contrast, the model underestimates the mean ion energy measured by Manenschijn et al.~\cite{Manenschijn1991b}. The self-bias voltage was 183~V, and the mean sheath voltage is estimated here as 230~V from the energy of the highest peaks. The density at the sheath edge was obtained from their ion current, $0.91 \times 10^{15}$~m$^{-3}$ at 4.7~Pa and $1.23 \times 10^{15}$~m$^{-3}$ at 10~Pa. The calculated widths of the sheath, 9.6~mm at 4.7~Pa and 7.3~mm at 10~Pa, are close to the 8 to 9~mm and 7 to 8~mm that they give for 200~V. The sensitivity of their analyser is proportional to the energy, so the ions of low energy are attenuated in the published distributions. After a correction for this, the measured mean ion energy, above 24~eV, is 0.56 and 0.57 of $e \overline{V}_\text{s}$, and the model gives 0.45 and 0.35. Their own calculation also gave more ions of low energy than their experimental data, and they mention collisions with the gas behind the orifice as a possible cause. A simulation at 2~Pa, with a density of $0.70 \times 10^{15}$~m$^{-3}$, is also included in figure~\ref{fig:Balance}.

The acceptance angle of the analysers does not explain these differences. It was designed as 4.7$^\circ$ by Manenschijn et al., and Wild and Koidl do not give it. If only the ions of the model within 4.7$^\circ$, or within 2$^\circ$, are counted, the mean ion energy changes by less than 0.01 of $e \overline{V}_\text{s}$ in the four cases.

The model therefore overestimates the mean ion energy measured by Wild and Koidl, and underestimates that measured by Manenschijn et al. The charge exchange cross section used here, $3.5 \times 10^{-19}$~m$^2$ at 100~eV, is close to the effective values of 3.7 and $4.9 \times 10^{-19}$~m$^2$ that Budtz-J{\o}rgensen et al.~\cite{Budtz2000} obtained from argon ion energies measured in a direct-current discharge. The experimental data of Wild and Koidl have more ions of low energy than the model, as if the ions had more collisions. In their own model, the ratio of the width of the sheath to the mean free path was adjusted to fit the experimental data. The values obtained, 2.5 at 1~Pa and 3.7 at 3~Pa, are higher than the 0.9 and 2.0 that correspond to the cross section they quote, $4 \times 10^{-19}$~m$^2$. The reason for this difference is not known.

\subsection{Energy of the neutrals}

Janes and B{\"o}rnig~\cite{Janes1993} measured the energy distribution of the neutrals that arrive within 2.5$^\circ$ of the normal. At 6.67~Pa and self-bias voltages of 300 and 400~V they found a maximum around 50~eV, which is not present at 100~V. The simulations were made for 100, 200, 300 and 400~V, with their measured electron temperature, and with their measured density as the density at the sheath edge. The model gives a broad maximum in the flux of neutrals within the same angle, between 50 and 70~eV at 300~V and between 50 and 105~eV at 400~V. At 100~V the flux is almost constant from 10 to 45~eV and then decreases. The maximum is therefore broader than in the experimental data, and at 400~V it extends to higher energies. The second structure that they report near 180~eV at 400~V is not found in the model. The comparison is qualitative, because the measured distributions are not corrected for the transmission of the instrument.

\subsection{Share of the energy brought by the neutrals}

We have not found a measurement of the share of the energy brought by the neutrals as a function of the pressure. However, the share can be estimated from the measured mean ion energy with equation~\ref{eq:Balance}. Table~\ref{tab:Shares} gives this estimate for the experimental data of Wild and Koidl and of Manenschijn et al., and the same estimate from the mean ion energy of the model in the same range of energies.

\begin{table*}[tb]
\caption{\label{tab:Shares}Share of the energy brought by the neutrals (\%), estimated from the mean ion energy of the experimental and the calculated IEDF, and calculated directly in the simulation with all the ions and neutrals.}
\begin{ruledtabular}
\begin{tabular}{lcccc}
 & Pressure & \multicolumn{2}{c}{Estimated with equation~\ref{eq:Balance} from the} & Calculated directly \\
 & (Pa) & experimental IEDF & calculated IEDF & in the simulation \\
\hline
Wild and Koidl~\cite{Wild1991} & 1 & 52 & 21 & 21 \\
 & 3 & 59 & 38 & 39 \\
Manenschijn et al.~\cite{Manenschijn1991b}, above 24~eV & 4.7 & 44 & 55 & 62 \\
 & 10 & 43 & 65 & 73 \\
\end{tabular}
\end{ruledtabular}
\end{table*}

Compared with the estimate from the experimental data, the model underestimates the share of the neutrals by 21 to 31 percentage points for the conditions of Wild and Koidl, and overestimates it by 11 to 22 percentage points for those of Manenschijn et al. The estimate is sensitive to the mean sheath voltage: with 200~V instead of 230~V, the share from the experimental data of Manenschijn et al. at 4.7~Pa would be 35~\% instead of 44~\%. It is also sensitive to the ions of low energy. In the model, 20~\% of the ions at 4.7~Pa and 32~\% at 10~Pa are below the limit of 24~eV, and without them the share is underestimated by approximately 8 percentage points.

A direct measurement would be a better test. Schlichting and Kersten~\cite{Schlichting2023} used a thermal probe as the collector of an RFEA. At a grounded electrode in argon at 2~Pa, 82~\% of the energy flux remained when the ions were blocked, and they assigned it mainly to fast neutrals. This value cannot be compared directly with the model. They attribute these neutrals to charge exchange in the bulk of the plasma, which is not included here, the ion energy was low, approximately 30~eV, and other sources of heat can be important. They did not measure at the powered electrode, but proposed it for future work. There the ion energy is higher compared with other sources of heat. This would allow a test of the results presented here and of equation~\ref{eq:Balance}, if the ion flux and the mean sheath voltage are measured and the heat from other sources, such as electrons, radiation and neutrals from the plasma, is separated.

\section{\label{Discussion}Discussion}

\subsection{What an RFEA does not detect}

For the sheath studied here, the energy flux calculated from an IEDF and an ion flux would be 14~\% below the total at 0.5~Pa and 70~\% below it at 10~Pa. This applies to an ideal RFEA that measures the IEDF at the electrode without error.

These values are for one voltage and one density. In general, the ratio of the width of the sheath to the mean free path of an ion of 100~eV has to be considered. If the sheath is approximately half a mean free path wide, ignoring the neutrals gives an error of approximately 15~\% in the energy. If it is wider than 2 or 3 mean free paths, the neutrals bring more energy than the ions. It is therefore not correct to interpret the lower ion energies measured at higher pressure as a softer bombardment. The energy distribution is softer, but the total energy per ion is similar for the same sheath voltage. The power also depends on the ion flux. A comparison of two processes at different pressures with an RFEA alone could lead to the wrong conclusion.

Equation~\ref{eq:Balance} gives a user of an RFEA a way to estimate the missing part. It requires the mean ion energy from the measured IEDF and the mean sheath voltage, which includes the plasma potential, and it does not require a model of the sheath or cross sections. The voltage has to be measured separately, and the collisions have to be mostly charge exchange, as in argon. If ions of low energy are lost in the instrument, the mean ion energy is too high and the share of the neutrals is underestimated. Collisions with the gas inside the RFEA have this effect. In separate simulations of an ideal RFEA with a stack of grids 1.0 to 1.8~mm long, the ions below approximately 50~eV are underestimated at pressures above approximately 2~Pa, and at 10~Pa the fraction of them that is measured is 17 to 32~\% lower than that of all the ions. These ions carry little energy, so for the conditions of table~\ref{tab:Conditions} this changes the estimated share by less than 2 percentage points at 10~Pa. The effect would be larger at a lower sheath voltage, where more of the ions have a low energy. The estimate gives the energy of the neutrals, but not their number or their angles, for which a model is necessary.

\subsection{Ions and neutrals as equivalent particles}

The combined distribution assumes that an ion and a neutral of the same energy have the same effect. They have the same mass, and at the energies considered here practically all the ions are neutralized at the surface~\cite{Lieberman2005}. This occurs immediately before the impact, for instance by Auger neutralization~\cite{Mizutani1988}. Apart from the neutralization and the emission of electrons, ions and neutrals are expected to have a similar effect on the surface~\cite{Lieberman2005}. Mizutani and Nishimatsu~\cite{Mizutani1988} compared both with neon at 400 and 700~eV. The sputtering yield of the neutrals was the same as that of the ions for copper, 0.9 to 1.0 of it for silicon, and 0.7 to 0.8 for SiO$_2$. This supports the assumption for copper and silicon, and indicates that it could overestimate the effect of the neutrals on SiO$_2$. We have not found this comparison for argon below 1~keV. The electrical damage to insulators is different, because the ions bring charge to the surface and the neutrals do not. In the work of Mizutani and Nishimatsu, neon ions of 250~eV charged a SiO$_2$ film on silicon until it broke down, while the neutrals caused much less damage and no breakdown~\cite{Mizutani1988}. An ion also releases energy when it is neutralized, in addition to its kinetic energy. This is at most the ionization energy of argon, 15.8~eV, and it is not included here. It is less than 7~\% of the mean ion energies of table~\ref{tab:Pressure}.

The energy is not the only quantity of interest, because sputtering has a threshold. With the yield of Steinbr{\"u}chel~\cite{Steinbruchel1989}, proportional to $E^{1/2} - E_\text{th}^{1/2}$, and a nominal threshold $E_\text{th}$ of 35~eV, the share of the neutrals in the sputtering of a flat surface is 16~\% at 0.5~Pa, 30~\% at 1.33~Pa and 69~\% at 10~Pa. These values are close to the shares of the energy. They are an estimate for normal incidence, with the same yield for ions and neutrals.

\subsection{Angles and high aspect ratio features}

The difference in the angles is important for HAR features, such as the channel holes of 3D NAND memories~\cite{Huang2019}. A particle that enters a feature of depth $h$ and diameter $d$ can reach the bottom without touching the side wall only if its angle is smaller than $\arctan(d/h)$. This is 5.7$^\circ$ for an aspect ratio of 10 and 1.1$^\circ$ for an aspect ratio of 50. A particle with a smaller angle can also hit the wall, if it enters close to it. For particles that enter a circular via at uniform positions, with the angles calculated here and a thermal velocity parallel to the electrode that corresponds to 300~K added as in section~\ref{Measurements}, the fraction of the energy with a clear path to the bottom at an aspect ratio of 50 is 60~\% for the ions and 34~\% for the neutrals at 1.33~Pa, and 46~\% and 10~\% at 10~Pa. For an aspect ratio of 10 it is 88~\% and 65~\% at 1.33~Pa, and 82~\% and 29~\% at 10~Pa. Most of the energy of the neutrals would therefore hit the side wall first in the features with the highest aspect ratio. This could contribute to the erosion of the mask and to the widening of the upper part of the feature, and it would not be observed in a measurement of the ions, even with an RFEA that resolves the angle.

This is only a geometrical estimate. The profile is not calculated here. B{\"o}rnig et al.~\cite{Bornig1996} simulated the etching of a profile with calculated angles of argon neutrals. The charge of the ions deflects them inside a dielectric feature, which does not occur with the neutrals, and particles are reflected at the side walls. Processes of this type normally use other gas mixtures and lower radio frequencies.

\subsection{Limits of the model}

The values depend on the sheath solution and on the cross sections. The model overestimates the mean ion energy measured by Wild and Koidl and underestimates that measured by Manenschijn et al. It therefore underestimates the share of the neutrals in the first case and overestimates it in the second, by 11 to 31 percentage points (table~\ref{tab:Shares}), and the shares given in table~\ref{tab:Pressure} are estimates. The decrease of the mean ion energy with the pressure is common to the model and to the experimental data of Wild and Koidl. The two values of Manenschijn et al. do not show it. At 0.5~Pa the mean free path of the sheath solution is close to the width of the sheath, which is the limit of the collisional solution, and the ions that are followed have a longer mean free path than that of this solution. The ions have no velocity parallel to the electrode at the sheath edge, so the angles below approximately 1$^\circ$ are underestimated in section~\ref{Results}. This makes the ions, and the fast neutrals they create, look more directed than they are. In the comparison with the measured angular widths, and in the estimate for HAR features, a thermal velocity was added after the transport of the ions and not at the sheath edge, so its effect on their collisions is not included. The statistical errors are not given in table~\ref{tab:Pressure}. They are small compared with the differences described above: the standard error of the mean ion energy is below 1~eV, and that of the value with the fewest particles, the ions beyond 10$^\circ$ at 0.5~Pa, is 3~\%. Neutrals created before the sheath are not included, nor the atoms that are reflected at the electrode, nor the excitation and ionization of the background gas by fast particles.

\subsection{Other gases}

The results presented here are specific to argon, a noble gas with a strong resonant charge exchange. Argon is a convenient case because its cross sections are better known than those of molecular gases, but it is not reactive. Semiconductor processes use reactive gases, in which the fast neutrals can also have a chemical effect. It is therefore important to extend this work to them.

Oxygen is a natural next step. The main ion of many oxygen discharges, O$_2^+$, also has resonant charge exchange with the background gas, and as a first approximation the same model can be used with other cross sections, without the dissociation and the reactions. However, the data in the literature are not consistent. The measured cross sections~\cite{Stebbings1963,Baer1978,Wilcox1981} for charge exchange of O$_2^+$ in O$_2$ differ by approximately a factor of two between experiments at some energies between 30~eV and 3~keV, and measurements of the angular scattering at these energies are scarce. Part of the difference can be due to the state of the ions, because the O$_2^+$ ions of a beam can be vibrationally or electronically excited, depending on how they were produced, and this changes the cross section. The share of the neutrals would depend directly on the data selected. A literature review of the collision cross sections of oxygen ions and neutrals is therefore needed before the model is applied to oxygen.

\section{\label{Conclusion}Conclusion}

A model was used to follow argon ions and the fast neutrals they create across a collisional radio-frequency sheath at 13.56~MHz, to determine which part of the bombardment of an electrode is not detected by an RFEA.

The energy that reaches the electrode per ion is almost independent of the pressure between 0.5 and 10~Pa, but the particles that carry it change. The share of the neutrals increases from 14~\% at 0.5~Pa to 27~\% at 1.33~Pa and 70~\% at 10~Pa. In the other conditions calculated, the share also depends mainly on the ratio of the width of the sheath to the mean free path of an ion of 100~eV, and it is one half when the ratio is between 2 and 3. An IEDF measured under these conditions describes only part of the bombardment, and the lower ion energies at higher pressure do not mean that less energy per ion reaches the surface.

The ions arrive close to the normal at all pressures. The neutrals have a wider distribution of angles, which becomes wider with the pressure. More than 80~\% of the particles above 35~eV that arrive at more than 10$^\circ$ from the normal are neutrals, and 98~\% at 10~Pa. This could be important for the side walls of HAR features.

The energy per ion corresponds to the mean sheath voltage within 6~\% in all the cases studied. The share of the neutrals can therefore be estimated as one minus the ratio of the mean ion energy to the mean sheath voltage. The balance is implicit in the work of Manenschijn and Goedheer~\cite{Manenschijn1991}. A user of an RFEA can apply it if the mean sheath voltage is measured separately and the IEDF is complete at low energy. It has been tested here with simulations only.

The calculated angular widths of ions and neutrals are similar to recent experimental data, with a similar ratio between them, but their decrease with the voltage is weaker. The model overestimates the mean ion energy measured by Wild and Koidl~\cite{Wild1991} at 1 and 3~Pa, and underestimates that measured by Manenschijn et al.~\cite{Manenschijn1991b} at 4.7 and 10~Pa. The calculated energy distribution of the neutrals has a broader maximum than that measured by Janes and B{\"o}rnig~\cite{Janes1993}. A measurement of the energy flux with the ions blocked, at a powered electrode and at different pressures, would be a valuable test, if the other sources of heat are separated.

The values given here are for argon, a maximum sheath voltage of 2000~V and a plasma density of $10^{16}$~m$^{-3}$ at the sheath edge. The next step is to extend the model to reactive gases, starting with oxygen, which first requires a literature review of the collision cross sections of oxygen ions and neutrals.

\renewcommand{\acknowledgmentsname}{Acknowledgements}
\begin{acknowledgments}
\textit{Use of artificial intelligence.} The original code of the ion transport was developed by
the author. Claude Code (Anthropic) and Codex (OpenAI) were used, under the supervision of the author, to review the code, to write
the part that follows the neutrals, to run the simulations, to analyse the data, to generate the plots, to search the literature,
to read values from published figures, and to draft and edit the text. The author reviewed the results and the text and takes full responsibility for the content of this publication.
\end{acknowledgments}

\section*{Data availability}
The code of the model, the scripts and the data that support the findings of this work are available from the author upon reasonable request.

\bibliography{references}

\end{document}